\documentclass[letterpaper, 10 pt, conference]{00_config/ieeeconf}
\IEEEoverridecommandlockouts
\usepackage[USenglish]{babel}
\usepackage{csquotes}

\usepackage{amsmath,amssymb,amsfonts}
\usepackage{algorithm} %
\usepackage{graphicx}
\usepackage{textcomp}

\usepackage[
        style=ieee,             %
        isbn=false,             %
        doi=false,              %
        giveninits=true,        %
        url=false,              %
        date=year,              %
        maxbibnames=99,         %
        minnames=1,             %
        maxnames=5,             %
        sorting=none,           %
        alldates=year
]{biblatex}

\AtEveryBibitem{%
  \iffieldundef{shortjournal}
    {}
    {\clearfield{journaltitle}%
     \renewbibmacro*{journal+issuetitle}{%
       \printtext{\mkbibemph{\printfield{shortjournal}}}%
       \setunit*{\addcomma\space}%
       \printfield{volume}%
       \setunit{\addcomma\space}%
       \printfield{number}%
       \setunit{\addcomma\space}%
       \printfield{eid}}}
}

\AtEveryBibitem{%
  \clearfield{pubstate}
}

\usepackage[nonumberlist,nomain,nogroupskip,section=section]{glossaries}

\usepackage{hyperref}
\hypersetup{hidelinks}

\usepackage{hyphenat}

\usepackage{environ}

\usepackage{booktabs}  %
\usepackage{array}     %
\usepackage{multirow}
\usepackage{makecell}

\usepackage{pifont}

\usepackage{etoolbox}

\usepackage{bm}         %
\usepackage{siunitx}	%

\usepackage{mathtools} %

\usepackage{hyphenat}           %
\usepackage{enumerate}
\usepackage{paralist}

\usepackage{xcolor} %

\usepackage{environ}
\usepackage[most]{tcolorbox}

\usepackage{tikz}
\usepackage{pgfplots}
\usetikzlibrary{external}
\pgfplotsset{compat=newest}
\usepgfplotslibrary{fillbetween}
\usetikzlibrary{math} %
\usetikzlibrary{shapes.geometric, arrows, positioning}
\usetikzlibrary{arrows.meta,fit, calc}

\newglossary[alg]{abb}{asi}{aso}{Abbreviations}

\newtheorem{definition}{Definition}

\newtheorem{remark}{Remark}

\newtheorem{proposition}{Proposition}
\newtheorem{lemma}{Lemma}

\addto\extrasUSenglish{%
}

\definecolor{myblue}{rgb}{0.00000,0.26667,0.58431}
\definecolor{mygreen}{rgb}{0.65000,0.81000,0.23000}
\definecolor{mygreenfill}{rgb}{0.74902,1.00000,0.00000} %
\definecolor{darkgreen}{RGB}{56, 110, 35}%
\definecolor{darkred}{rgb}{0.38431,0.04314,0.04314}%
\definecolor{myorange}{RGB}{199,103,8}%

\newacronym{CAS}{CAS}{computer algebra system}
\newacronym{fastrack}{FaSTrack}{fast and safe tracking}
\newacronym{MEM}{MEM}{maximum error measure}
\newacronym{WTE}{WTE}{worst-case tracking error}

\newacronym{ODE}{ODE}{ordinary differential equation}
\newacronym{PDE}{PDE}{partial differential equation}
\newacronym{RTD}{RTD}{Reachability\hyp{}based Trajectory Design}
\newacronym{SOS}{SOS}{sum-of-squares}
\newacronym{TEB}{TEB}{tracking error bound}

\newacronym{NUP}{NUP}{nonusable part}
\newacronym{UP}{UP}{usable part}
\newacronym{BNUP}{BNUP}{boundary of the nonusable part}
\newacronym{BUP}{BUP}{boundary of the usable part}

\newacronym{ip}{IP}{inward-facing part}
\newacronym{bip}{BIP}{boundary of the inward-facing part}

\newacronym{ceg}{CEG}{captivity-escape game}

\newacronym{vi}{VI}{variational inequality}
\newacronym{cbvf}{CBVF}{Control Barrier Value Function}

\newacronym{hj}{HJ}{Hamilton-Jacobi}
\newacronym{mpc}{MPC}{model predictive control}
\newacronym{cbf}{CBF}{control barrier function}
\newacronym{rcbf}{RCBF}{robust control barrier function}
\newacronym{ncbf}{NCBF}{nonsmooth control barrier function}
\newacronym{sos}{SOS}{Sum-of-squares}
\newacronym{qp}{QP}{quadratic program}
\newacronym{hara}{HARA}{Hazard analysis and risk assessment}
\newacronym{odd}{ODD}{operational design domain}
\newacronym{ics}{ICS}{inevitable collision states}
\newacronym{vv}{V\&V}{verification and validation}
\newacronym{mpsf}{MPSF}{Model Predictive Safety Filter}
\newacronym{pde}{PDE}{partial differential equation}

\newcommand{\vx}{x}                 %
\newcommand{\vu}{u}                 %
\newcommand{\vd}{d}                 %
\newcommand{\vf}{f}                 %
\newcommand{\vp}{p}
\newcommand{\vStrategyNA}{\gamma}      %
\newcommand{\vStrategyFeedback}{\pi}      %

\newcommand{\controlSafety}{\pi^\star}     %
\newcommand{\controlNominal}{\pi_{\text{n}}}      %

\newcommand{\vxVar}{\bar{x}}
\newcommand{\vuVar}{\bar{u}}
\newcommand{\vdVar}{\bar{d}}
\newcommand{\vpVar}{\bar{p}}
\newcommand{\vyVar}{\bar{y}}

\newcommand{\decay}{\rho}

\newcommand{\sizeX}{n}
\newcommand{\sizeU}{m}
\newcommand{\sizeD}{w}

\newcommand{\admissX}{\mathcal{X}}     %
\newcommand{\admissU}{\mathcal{U}}     %
\newcommand{\admissD}{\mathcal{D}}     %
\newcommand{\admissNAStrategies}{\Gamma}      %
\newcommand{\admissFeedbackStrategies}{\Pi}      %

\newcommand{\safeSet}{\operatorname{Viab}(\admissX)}               %
\newcommand{\invSet}{\mathcal{C}}

\newcommand{\decayHelper}{\mu}
\newcommand{\level}{\beta}

\newcommand{\JGD}{J_{\text{GD}}}
\newcommand{\VGD}{V_{\text{GD}}}

\newcommand{\classKappa}{\mathcal{K}}
\newcommand{\vh}{h}
\newcommand{\vhNonsmooth}{h_{\invSet}}

\newcommand{\Scap}{\Lambda}            %
\newcommand{\Zesc}{\mathcal{V}^-}      %
\newcommand{\Zcap}{\mathcal{V}^+}      %

\newcommand{\vSolTrj}{\xi}             %

\newcommand{\valuef}{V}

\newcommand{\identPU}{\textit{PU}}               %
\newcommand{\identPD}{\textit{PD}}               %

\newcommand{\R}[1]{%
  \ifstrequal{#1}{1}{%
    \mathbb{R}%
  }{%
    \mathbb{R}^{#1}%
  }%
}

\newcommand{\C}[1]{%
  \ifstrequal{#1}{1}{%
    \mathbb{C}%
  }{%
    \mathbb{C}^{#1}%
  }%
}

\newcommand{\Z}[1]{%
  \ifstrequal{#1}{1}{%
    \mathbb{Z}%
  }{%
    \mathbb{Z}^{#1}%
  }%
}

\newcommand{\overleftsmallarrow}{\mathpalette{\overarrowsmall@\leftarrowfill@}}
\newcommand{\overarrowsmall@}[3]{%
  \vbox{%
    \ialign{%
      ##\crcr
      #1{\smaller@style{#2}}\crcr
      \noalign{\nointerlineskip}%
      $\m@th\hfil#2#3\hfil$\crcr
    }%
  }%
}
\def\smaller@style#1{%
  \ifx#1\displaystyle\scriptstyle\else
    \ifx#1\textstyle\scriptstyle\else
      \scriptscriptstyle
    \fi
  \fi
}
\makeatother

\title{\LARGE \bf
Robust and Nonsmooth Control Barrier Functions Based on Captivity--Escape Games
} %

\author{Manuel Hess, Janne Bosch, Christopher Bohn, and Sören Hohmann%
\thanks{All authors are with the Institute of Control Systems (IRS) at the Karlsruhe Institute of Technology (KIT), Karlsruhe, Germany. The first three authors contributed equally to this work. Corresponding author is Manuel Hess, {\tt\small manuel.hess@kit.edu}.}%
}

\AddToHookNext{shipout/foreground}{%
  \put(0.5\paperwidth,-0.42in){\makebox(0,0)[t]{\parbox{\textwidth}{\centering\footnotesize
    This work has been accepted for publication at the 2026 IEEE Conference on Decision and Control (CDC).}}}%
  \put(0.5\paperwidth,-\paperheight+0.3in){\makebox(0,0)[b]{\parbox{\textwidth}{\centering\scriptsize
    \copyright~2026 IEEE. Personal use of this material is permitted. Permission from IEEE must be obtained for all other uses, in any current or future media, including reprinting/republishing this material for advertising or promotional purposes, creating new collective works, for resale or redistribution to servers or lists, or reuse of any copyrighted component of this work in other works.}}}%
}

\begin{document}

\maketitle
\thispagestyle{empty}
\pagestyle{empty}

\begin{abstract}
This paper presents a method for constructing \glspl{cbf} that ensure robust control invariance for sets with potentially nonsmooth boundaries. In general, the maximal robust control invariant set of constrained systems exhibits a nonsmooth boundary. However, existing approaches rely on smooth \glspl{cbf}, which induce conservatism, as invariance can only be ensured for subsets with smooth boundaries. This motivates the use of nonsmooth \glspl{cbf} that have the potential to capture the maximal robust control invariant set. Therefore, we complement an existing method for constructing robust control invariant sets through a captivity--escape differential game of kind to provide a \gls{cbf} representation of the resulting set. To enable runtime intervention for safety-critical control, we employ an optimal-decay \gls{cbf}-\gls{qp}. The optimal-decay \gls{cbf}-\gls{qp} determines an admissible rate of change of the barrier function along the system dynamics online, thereby ensuring feasibility of the optimization problem without compromising invariance. In addition, we propose a \gls{cbf} construction method that uses nested invariant sets obtained via the game of kind. We show that the resulting barrier function coincides with the value function of the related game of degree under given assumptions. We demonstrate the proposed construction methods in a numerical example and illustrate the effectiveness of the runtime intervention.
\end{abstract}
\glsreset{cbf}
\glsreset{qp}

\begin{keywords}
Control barrier functions,
invariant sets, differential games, captivity--escape games, safety-critical control.
\end{keywords}

\section{Introduction} \label{sec:introduction}

Safety is essential for autonomous systems, particularly when operating in environments where failures can cause harm to humans. In such settings, hazardous situations, in particular those arising from dynamic obstacles, must be detected at runtime and avoided through appropriate control actions. Because exhaustive prior validation of the control strategy is impractical in open and uncertain environments, it is highly desirable to ensure safety directly at runtime~\cite{hess.2026}.

A common strategy for runtime safety assurance is to enforce invariance of a safe set by safeguarding a nominal control policy and intervening whenever the system would otherwise leave this set \cite{hsu.2024}. To avoid conservatism, the employed invariant set should be as large as possible, with the ideal choice being the maximal robust control invariant set, also referred to as the viability kernel~\cite{aubin.2011}. %

Computing the viability kernel is commonly addressed using \gls{hj} reachability analysis~\cite{mitchell.2005}. In this framework, a pursuit-evasion differential game between the controller and a bounded adversarial disturbance is formulated. The associated value function characterizes the maximal robust control invariant set and directly yields a control strategy that can be used to ensure runtime safety~\cite{chen.2021}.
However, this approach is limited in numerical accuracy and its computational cost is high and grows exponentially with increasing system dimension~\cite{mitchell.2005, chen.2021,bohn.2025}.
In addition, existing runtime implementations (e.g. \cite{chen.2021}) rely on switching inputs at the boundary of the invariant set, resulting in discontinuous control inputs and potential chattering~\cite{choi.2021}.

An alternative approach for runtime safety assurance that avoids such discontinuities is provided by \glspl{cbf} \cite{wieland.2007,ames.2017}. \glspl{cbf} are functions whose zero-superlevel sets define invariant sets.
By employing an optimization problem based on a \gls{cbf}, a nominal control input is minimally modified at runtime to regulate the approach to the boundary of the set at a tunable rate, resulting in smooth control inputs. Robust extensions further enable to account for bounded disturbances, e.g. \cite{cohen.2022}. %

A central challenge lies in constructing suitable \glspl{cbf}, as deriving valid barrier functions for nonlinear systems is nontrivial, particularly for constraints with high relative degree~\cite{garg.2024}.
Furthermore, \gls{cbf} constructions, as presented in~\cite{ames.2017, garg.2024,wieland.2007}, are based on a smooth barrier function, thus resulting in a smooth boundary of the invariant set. This is restrictive, as the maximal robust control invariant set generally exhibits a nonsmooth boundary \cite{aubin.2011}. Consequently, a smooth \gls{cbf} cannot, in general, represent the maximal robust control invariant set and instead certifies a more conservative invariant set \cite{choi.2021}. %

This reveals a structural mismatch between the nonsmooth boundary of the maximal robust control invariant set and the smoothness assumptions of the \gls{cbf} formulation.
It motivates approaches that  exploit the full extent of invariant sets and combine them with the favorable runtime properties of \glspl{cbf}~\cite{hsu.2024}.
Therefore, our goal is to ensure robust control invariance for a set  with nonsmooth boundaries while enabling efficient runtime intervention with smooth control inputs. Accordingly, the objectives of this work are:

\noindent\textbf{Objective 1:} Construct a set that closely approximates the maximal robust control invariant set using a computationally efficient method.

\noindent\textbf{Objective 2:} Derive a control policy that yields smooth control inputs and %
enables a tunable rate of approach to the boundary, analogous to smooth \gls{cbf}-based control.

\subsection{Related Works}

In multi-agent systems, constraints can be encoded through Boolean compositions of multiple barrier functions, which can be represented as a single nonsmooth \gls{cbf}~\cite{glotfelter.2017, ong.2023}.
Similar nonsmooth \glspl{cbf} are also considered in motion-planning contexts involving human-robot interaction~\cite{zehfroosh.2022}. However, in these approaches, nonsmoothness arises from combining multiple constraints rather than from a  construction of a \gls{cbf} representing the maximal control invariant set.

Conditions for invariance under piecewise smooth barrier functions are studied in \cite{cortes.2024}. In that work, invariance is established by verifying a barrier condition within each smooth region, together with additional conditions at the interfaces between regions. A related construction is proposed in \cite{samanipour.2024}, where piecewise barrier functions are learned using neural networks with a piecewise affine structure. %
However, existing approaches rely on approximations of the maximal invariant set, do not address robust invariance, and are restricted to specific system classes.

The most general description of  robust and nonsmooth \glspl{cbf} is provided by \glspl{cbvf}, introduced in \cite{choi.2021} and further refined in \cite{hirsch.2025}, which establish a link between \glspl{cbf} and \gls{hj} reachability analysis \cite{mitchell.2005}. \glspl{cbvf} characterize barrier certificates of maximal robust control invariant sets via viscosity solutions of \gls{hj} partial differential equations.
However, this approach inherits the well-known scalability limitations of \gls{hj} reachability methods. While theoretically powerful, a systematic and computationally efficient construction of robust and nonsmooth \glspl{cbf} remains an open problem.

\subsection{Contribution}

We present a systematic and constructive approach to determine robust and nonsmooth \glspl{cbf}. %

We address Objective~1 by building on a recently proposed method for constructing  robust control invariant sets~\cite{bohn.2025} based on a captivity--escape game of kind without relying on \gls{hj} reachability analysis. Therefore, the proposed approach
 is computationally efficient and ensures numerical accuracy~\cite{bohn.2025}. %

To address Objective~2, we show that an admissible nonsmooth \gls{cbf} always exists for the constructed set. Building on this result, we introduce a convex optimization problem that jointly computes a smooth control input and an admissible rate of change of the barrier function along the dynamics.

In addition, we demonstrate a construction method based on nested invariant sets obtained through the game of kind.
We show that this CBF formulation admits a game-of-degree
interpretation and satisfies a corresponding \gls{hj}-type variational
inequality.

\section{System Model and Preliminaries}

Let a dynamic system be given by a state $\vx(t) \in \R{\sizeX}$, an input $\vu(t) \in \admissU \subset \R{\sizeU}$, a disturbance $\vd(t) \in \admissD \subset \R{\sizeD}$, and the following \gls{ODE}

\begin{equation} \label{eq:dynamics}
    \dot{\vx}(t)=\vf(\vx(t), \vu(t), \vd(t)).
\end{equation}
 The function $\vf: \R{\sizeX} \times \admissU \times \admissD \rightarrow \R{\sizeX}$ is  continuously differentiable and locally Lipschitz in $\vx(t)$ for fixed $\vu(t)$ and $\vd(t)$, and continuous in $\vu(t)$ and $\vd(t)$. The system dynamics are control affine in $\vu(t)$ and separable in $\vu(t)$ and $\vd(t)$ with
\begin{equation} \label{eq:dynamics_control_affine}
    f(\vx(t),\vu(t),\vd(t)) := f_0(\vx(t),\vd(t)) + f_u(\vx(t))\vu(t),
\end{equation}
where
$f_0 : \R{\sizeX}  \times \admissD \rightarrow \R{\sizeX} $
denotes the drift dynamics including the disturbance input, and
$f_u : \R{\sizeX} \rightarrow \R{\sizeX \times \sizeU}$
denotes the input matrix.
The sets $\admissU$ and $\admissD$ are compact and $\admissU$ is convex. With $\vxVar \in \R{\sizeX}$, we denote a point in the state space, independent of time.

    Given an initial state $\vx_0 = \vx(t_0) \in \R{\sizeX}$ at initial time $t_0 \in \R{1}$, and the measurable signals $\vu:[t_0,t]\rightarrow\admissU$ %
    and  $\vd:[t_0,t]\rightarrow\admissD$%
    , there exists a unique trajectory
    \begin{equation}\label{eq:trajectory}
        \vSolTrj(\cdot;t_0,\vx_0,\vu,\vd):[t_0,t]\rightarrow\R{\sizeX},
    \end{equation}
    that satisfies \eqref{eq:dynamics} almost everywhere {\cite[Ch. 2, Thm. 1.1]{coddington.1955}}. Whenever the arguments are clear from the context, we write $\vSolTrj(t)$ for notational brevity.

Consider a compact set $\admissX \subset \R{\sizeX}$ that defines admissible states of the system \eqref{eq:dynamics}, incorporating system limitations and excluding environmental constraints such as obstacles.
In the nominal case, without the considerations of a disturbance $\vd(t)$, safety is understood as forward invariance of $\admissX$ \cite{hsu.2024}, i.e., for any $\vx_0 \in \admissX$, the trajectory satisfies $\vSolTrj(t) \in \admissX$ for all $t \in [t_0, \infty)$.
For a robust safety analysis, a worst-case disturbance is considered. In particular, the disturbance is modeled as $\vd = \vStrategyNA(\vx,\vu)$, where $\vStrategyNA \in \admissNAStrategies$ is an admissible strategy from the set of nonanticipative strategies $\admissNAStrategies$~\cite{mitchell.2005}. %

\begin{definition}[Robust Control Invariance] \label{def:robust _control_invariance}
Let $\invSet \subseteq \admissX$ be a compact set. The set $\invSet$ is robust control invariant under the dynamics \eqref{eq:dynamics} if for every initial state $\vx_0 \in \invSet$ %
it holds that for any admissible disturbance strategy $\vStrategyNA \in \admissNAStrategies$ there exists a control signal  $\vu : [t_0,t] \rightarrow\admissU$ such that
\begin{equation}
    \vSolTrj(t;t_0,\vx_0,\vu,\vStrategyNA(\vx,\vu)) \in \invSet
    \quad \forall t \in [t_0, \infty) .
\end{equation}

\end{definition}

    \begin{definition} [Viability Kernel, \cite{aubin.2011}] \label{def:viab_kernel}
        The maximal subset of $\admissX$ that is robust control invariant is referred to as the viability kernel  $\safeSet \subseteq \admissX$.
    \end{definition}

A robust \gls{cbf} \cite{cohen.2022} %
provides a certificate for robust control invariance of the set based on an allowed decay (rate of change of the \gls{cbf} along the system dynamics). The decay is limited by a class-$\classKappa$ function.

    \begin{definition} [Class-$\classKappa$]

A function $ \alpha: \R{+} \to \R{+} $ is said to be of class $ \classKappa $, denoted by $ \alpha \in \classKappa $, if it is continuous, strictly increasing, and satisfies $ \alpha(0)=0 $. %

    \end{definition}

\begin{definition}[Zero-Superlevel Set] \label{def:superlevelset}
Let $h:\mathbb{R}^n\to\mathbb{R}$ be continuous. The zero-superlevel set
$\mathcal C\subseteq\mathbb{R}^n$ of $h$ is defined as
$$
\mathcal C:=\{\vxVar\in\mathbb{R}^n\mid h(\vxVar)\ge0\}.
$$
\end{definition}

\begin{definition} [Robust Control Barrier Function] \label{def:smooth_cbf}
Let $\invSet \subset \R{\sizeX}$ be the zero-superlevel set of a continuously
differentiable function $h:\R{\sizeX}\rightarrow\R{1}$.
The function $h$ is a smooth robust \acrlong{cbf} for  dynamics
\eqref{eq:dynamics} if there exists a function $\alpha \in \classKappa$ such that for all $\vxVar \in \invSet$
\begin{equation}
\max_{\vuVar\in\admissU}\;
\min_{\vdVar\in\admissD}
\nabla \vh(\vxVar)^\top\, \vf(\vxVar,\vuVar,\vdVar)
\ge -\alpha(\vh(\vxVar)).
\label{eq:robust_cbf}
\end{equation}
\end{definition}

If $h$ satisfies \eqref{eq:robust_cbf} for all $\vxVar \in \invSet$ for a given $\alpha \in \classKappa$, a nonempty set of  inputs  that ensure robust invariance always exists \cite{cohen.2022}. Then,  $\invSet$ is  robust control invariant.

\section{Construction of Robust Control Invariant Sets via Captivity--Escape Games}
\label{sec:construct_inv_set}
    To address Objective~1, we adopt the notation of the captivity--escape game introduced in~\cite{bohn.2025} and consider its game-of-kind formulation to characterize the boundary of a robust control invariant set $\invSet \subseteq \admissX$ (see Definition \ref{def:robust _control_invariance}). We follow the construction method proposed in~\cite{bohn.2025}, while related concepts have been explored in~\cite{esterhuizen.2020, dona.2013, bohn.2025b}.
\subsection{Captivity--Escape Game of Kind} \label{sec:game_of_kind}

A captivity--escape game is a deterministic zero-sum differential game with two players (\identPU\ and \identPD ) and the dynamics given by \eqref{eq:dynamics}. The player \identPU\ controls the input $\vu(t)$ and applies a state-feedback strategy
$\vu = \vStrategyFeedback(\vx)$, with $\vStrategyFeedback \in \admissFeedbackStrategies$, where the set of admissible feedback strategies is given by $\admissFeedbackStrategies$. %
The opposing player \identPD\ controls the disturbance $\vd(t)$ and applies a nonanticipative strategy $\vd = \vStrategyNA(\vx, \vu)$, with $ \vStrategyNA \in \admissNAStrategies$.

The game is played within the so-called captivity set $\Scap \subset  \R{\sizeX}$, defined as the compact set (see~\cite{esterhuizen.2020})
    \begin{equation} \label{eq:def_captivity_set}
\Scap := \{\vxVar \in \R{\sizeX} \mid  g_i(\vxVar) \le 0,\; i=1,\dots,p\},
\end{equation}
where $g_i:\R{\sizeX}\rightarrow\R{1}$ are continuously differentiable functions.
The boundary of $\Scap$ is given by $\partial \Scap \subseteq \bigcup_{i=1}^{p}\{\vxVar \mid  g_i(\vxVar)=0\}$.

Starting from an initial state $\vx_0 \in \Scap$, player \identPU\ aims to keep the state inside $\Scap$ (captivity), whereas player \identPD\ attempts to steer the state outside of $\Scap$ (escape).  The game terminates once player  \identPD\ achieves escape ($x(t) \notin \Scap$).
\begin{definition} [Game of Kind]
The game-of-kind formulation of the captivity--escape game characterizes whether escape occurs. Accordingly, the objective functional is
\begin{equation}
    J(\vx_0, \vu, \vd) :=
    \begin{cases}
        +1, & \text{if } \vSolTrj(t) \in \Scap \;\; \forall t \in [t_0, \infty), \\
        -1, & \text{otherwise}.
    \end{cases}
\end{equation}

\end{definition}

Let $\valuef : \Scap \to \{-1,+1\}$ denote the value function of the game, describing the optimal outcome at state $\vxVar \in \Scap$ with
\begin{equation}
\valuef(\vxVar)
:=
\sup_{\vStrategyFeedback \in \admissFeedbackStrategies}
\inf_{\vStrategyNA \in \admissNAStrategies}
J\!(
    \vxVar,
    \vStrategyFeedback(\vSolTrj(\cdot)),
    \vStrategyNA(\vSolTrj(\cdot), \vStrategyFeedback(\vSolTrj(\cdot)))
).
\end{equation}

    The captivity set $\Scap$ can be partitioned according to the value function $\valuef(\vxVar)$ into the captivity zone $\Zcap := \{\vxVar \in \Scap \mid \valuef(\vxVar) = +1\} \subseteq \Scap$ and the escape zone $\Zesc := \Scap \setminus \Zcap \subseteq \Scap$

 For every initial state $\vxVar \in \Zcap$ there exists a feedback strategy $\vStrategyFeedback \in \admissFeedbackStrategies$ such that for all admissible disturbance strategies $\vStrategyNA \in \admissNAStrategies$, the trajectory $\vSolTrj(t)$ remains in $\Zcap$ for all $t \in [t_0, \infty)$ \cite{bohn.2025}. This implies that $\Zcap$ is robust control invariant\footnote{Note that this constitutes a stronger feedback-based invariance property than that required in Definition~\ref{def:robust _control_invariance}, where the order of the quantifiers is reversed. In this work, however, we restrict our analysis to
the weaker invariance notion of Definition~\ref{def:robust _control_invariance}.}.
Either $\Zcap$ or $\Zesc$ may be empty: $\Zesc = \emptyset$ if $\valuef(\vxVar)=+1$ for all $\vxVar \in \Scap$, and $\Zcap = \emptyset$ if $\valuef(\vxVar)=-1$ for all $\vxVar \in \Scap$.

\subsection{Characterization of the Game Solution}
    Given a compact nonempty captivity zone $\Zcap \subseteq \Scap$, the (Bouligand) tangent cone to $\Zcap$ at $\vxVar \in \Zcap $ is defined as
\begin{equation} \label{eq:tangent_cone}
\mathcal T_{\Zcap}(\vxVar)
=
\Bigl\{
v \in \mathbb{R}^\sizeX
\;\Big|\;
\liminf_{\tau \to 0^+}
\frac{\mathrm{dist}(\vxVar + \tau v, \Zcap)}{\tau}
= 0
\Bigr\}.
\end{equation}
where $\operatorname{dist}(y, \Zcap):=\min _{z \in \Zcap}\|y-z\|$ as in \cite{aubin.2011}.

The tangent cone characterizes all directions that do not immediately
leave $\Zcap$.
For interior points $\vxVar \in\mathrm{Int}(\Zcap)$ one has $\mathcal T_{\Zcap}(\vxVar)=\mathbb{R}^\sizeX$,
whereas on the boundary, only inward-pointing directions are part of the tangent cone.

\begin{lemma} \label{lemma:invariance_cone}
For all $\vxVar \in \Zcap$, it holds that
\begin{equation} \label{eq:cone_condition}
\exists \vuVar \in \admissU \;\; \forall \vdVar \in \admissD:
f(\vxVar,\vuVar,\vdVar) \in T_{\Zcap}(\vxVar).
\end{equation}
\end{lemma}

\begin{proof}
Follows from the feedback-based invariance property of the game
and the corresponding necessary tangency condition; see, e.g.,~\cite{aubin.2011}.%
\end{proof}

Assume $\Zcap$ is compact, then the boundary of the captivity zone $\partial \Zcap$ can be partitioned into the so-called \gls{ip} and a closed barrier \cite{esterhuizen.2020}, on each of which the invariance condition \eqref{eq:cone_condition} reduces to a particular form.

The \gls{ip} consists of points $\vxVar \in \partial \Zcap \cap \partial \Scap$ at which a single constraint is active, i.e., $\exists! i: g_i(\vxVar)=0,  \; g_j(\vxVar)<0\ \forall j \neq i$.  At such points, the tangent cone \eqref{eq:tangent_cone} is given by
$\mathcal T_{\Zcap}(\vxVar)=\{ w \in \R{\sizeX} \mid \nabla g_i(\vxVar)^\top w \le 0 \}$, such that the invariance condition \eqref{eq:cone_condition} reduces to
\begin{equation} \label{eq:def_nup}
\min _{\vuVar \in \admissU} \max _{\vdVar \in \admissD} \nabla g_i(\vxVar)^{\top} f\left(\vxVar, \vuVar, \vdVar\right) \leq 0.
\end{equation}
Thus, the \gls{ip} is characterized by states $\vxVar \in \partial \Zcap$ at which player \identPD\ cannot instantaneously force the system to leave $\Scap$ in the outward normal direction $\nabla g_i(\vxVar)$ \cite[Sec.~4.7]{isaacs.1999}.

Similarly, the closed barrier consists of the points $\vxVar \in \partial \Zcap \cap \mathrm{Int}(\Scap)$. At points where the boundary is differentiable, the outward normal $\vpVar \in \R{\sizeX}$ of $\partial \Zcap$ exists, and the invariance condition \eqref{eq:cone_condition} reduces to a constraint on the normal component. Due to optimality, it holds with equality, yielding the so-called semipermeability property \cite[Thm.~10.5.19]{aubin.2011},

\begin{equation} \label{eq:def_semi_surf}
    \min_{\vuVar \in \admissU} \max_{\vdVar \in \admissD}
    \vpVar^{\top} f(\vxVar,\vuVar,\vdVar) = 0.
\end{equation}

The outward normal vector $\vpVar$ coincides with the costate associated with trajectories $\vSolTrj(t)$ evolving along the barrier for which a Pontryagin-type maximum principle applies. In particular, the dynamics are given by the canonical equations

\begin{equation} \label{eq:canonical_eq}
\begin{aligned}
    \dot{\vx}(t) &= f(\vx(t),\vu^\star(t),\vd^\star(t)),  \\
    \dot{\vp}(t) &= -\frac{\partial H(\vx(t),\vu^\star(t),\vd^\star(t),\vp(t))}{\partial \vx},
\end{aligned}
\end{equation}
with the Hamiltonian
\begin{equation}
    H(\vx(t),\vu(t),\vd(t),\vp(t)) = \vp(t)^{\top} f(\vx(t),\vu(t),\vd(t)).
\end{equation}
The corresponding trajectories satisfy a saddle-point condition of the Hamiltonian, where the optimal inputs $\vu^\star$ and $\vd^\star$ are obtained pointwise in time by
\begin{equation} \label{eq:optimal_inputs}
    \min_{\vu(t) \in \admissU}
    \max_{\vd(t) \in \admissD}
    H(\vx(t),\vu(t),\vd(t),\vp(t)).
\end{equation}

Since semipermeable surfaces and the \gls{ip} cannot be crossed in the escape direction under optimal play, we use them to construct a robust control invariant set within $\admissX$.

\subsection{Construction Procedure} \label{sec:construc_inv_set}

The construction of a robust control invariant set $\invSet \subseteq \admissX$  by employing a captivity--escape game builds on \cite{bohn.2025} and proceeds with the following steps.

\noindent \textbf{1. Captivity set:}
Define a compact captivity set $\Scap \subseteq \admissX$.\footnote{Ideally, $\Scap$ is chosen as large as possible. If the admissible set $\admissX$ admits a boundary representation that is compatible with the construction procedure, a natural choice is $\Scap = \admissX$. Otherwise, $\Scap$ can be selected as an inner approximation of $\admissX$ that satisfies the required construction conditions.}

\noindent \textbf{2. Inward-facing condition:}
Identify all points $\vxVar \in \partial \Scap$ with a unique active constraint,
$
\exists!\, i: g_i(\vxVar)=0, g_j(\vxVar)<0 \ \forall j\neq i,
$
that satisfy condition~\eqref{eq:def_nup}. Points with multiple active constraints are verified using the cone condition~\eqref{eq:cone_condition}.

\noindent \textbf{3. \Gls{bip}:}
Determine points $\vxVar \in \partial \Scap$ where $\nabla g_i(\vxVar)$ exists and \eqref{eq:def_nup} holds with equality, i.e.,
$
    \min_{\vuVar \in \admissU} \max_{\vdVar \in \admissD}
    \nabla g_i(\vxVar)^\top f(\vxVar,\vuVar,\vdVar) = 0.
$
These points define terminal conditions for the canonical equations \eqref{eq:canonical_eq} at terminal time $t = \tau$:
\begin{equation} \label{eq:terminal_cond_canonical_eq}
    \vx(\tau)=\vxVar, \qquad
    \vp(\tau)=\nabla g_i(\vxVar).
\end{equation}

\noindent \textbf{4. Semipermeable surfaces:}
Backward integration of the canonical equations \eqref{eq:canonical_eq} from terminal conditions \eqref{eq:terminal_cond_canonical_eq} with optimal inputs  $\vu^\star$ and $\vd^\star$ solving \eqref{eq:optimal_inputs} generates trajectories $\vSolTrj(t)$ that form semipermeable surfaces of the barrier. Smooth connections to the \gls{bip} are ensured as in \cite{bohn.2025}, such that the invariance condition \eqref{eq:cone_condition} holds.

\noindent \textbf{5. Closed set:}
Check whether, with the generated semipermeable surfaces, a set $\invSet \subset\Scap$ is enclosed. The resulting boundary $\partial \invSet$ must consist solely of smooth segments satisfying either the \gls{ip} condition~\eqref{eq:def_nup} or the semipermeability condition~\eqref{eq:def_semi_surf}.

\noindent \textbf{6. Invalid segments:}
Discard all surface segments that do not contribute to a valid enclosing boundary of $\invSet$. In particular, segments extending beyond intersections are redundant, as semipermeability and the \gls{ip} condition provide only necessary conditions for invariance.

\noindent \textbf{7. Nonsmooth points:}
Inter\-sections (including self-inter\-sections) lead to nondifferentiable points of $\partial \invSet$, potentially causing leaking corners \cite{lewin.1994}. These points must be verified using the cone condition \eqref{eq:cone_condition}.

If the cone condition holds at all nondifferentiable points and the boundary satisfies the semipermeability or \gls{ip} conditions, the resulting set $\invSet$ is robust control invariant \cite{bohn.2025}. Otherwise, the construction must be repeated with a modified choice of $\Scap \subseteq \admissX$.
Since $\invSet \subseteq \Scap \subseteq \admissX$, the constructed set $\invSet$ is also a robust control invariant subset of $\admissX$. Therefore, the proposed procedure achieves Objective~1.

\section{Construction of Control Barrier Functions via Game-of-Kind Formulation} \label{sec:method}

To address Objective~2, we aim to represent the invariant set obtained in \autoref{sec:construc_inv_set} by a \gls{cbf} and derive a control policy via runtime optimization.

\subsection{Admissible Nonsmooth CBFs}
To represent an invariant set constructed in \autoref{sec:construc_inv_set} by a \gls{cbf}, a differentiable \gls{cbf} as in Definition~\ref{def:smooth_cbf} is generally not sufficient. Therefore, we introduce a nonsmooth \gls{cbf}.

\begin{definition} \label{def:superlevel_set_of_nonsmooth_h}
Let $\invSet \subset \R{\sizeX}$ be a compact set with piecewise smooth boundary $\partial \invSet$. Moreover, assume that on each smooth component either \eqref{eq:def_nup} or \eqref{eq:def_semi_surf} holds.
A function $\vhNonsmooth: \R{\sizeX} \to \R{1}$ is a nonsmooth
\gls{cbf} for $\invSet$ if it is locally Lipschitz, its zero-superlevel
set (see Definition~\ref{def:superlevelset}) coincides with $\invSet$, and
$
\vhNonsmooth(\vxVar)>0 \;
\forall \vxVar\in\operatorname{Int}(\invSet).
$
\end{definition}

\begin{remark}
Since $\vhNonsmooth$ is locally Lipschitz, it is differentiable almost everywhere {\cite[Theorem 3.2]{evans.2015}}. In the following, all statements involving $\nabla \vhNonsmooth(\vxVar)$ are understood to hold for all $\vxVar \in \invSet$ where the gradient exists.
\end{remark}

\begin{definition}
\label{def:gamma}
We define the decay rate of $\vhNonsmooth$ along the dynamics $\vf$ at $\vxVar \in \invSet$ %
as $\decay(\vxVar,\vuVar,\vdVar)
:=\nabla \vhNonsmooth(\vxVar)^\top f(\vxVar,\vuVar,\vdVar)$. The corresponding optimal decay rate is given by
\begin{equation}
\decay^\star(\vxVar)
:=
\sup_{\vuVar \in \admissU} \inf_{\vdVar \in \admissD}
\nabla \vhNonsmooth(\vxVar)^\top f(\vxVar,\vuVar,\vdVar).
\end{equation}

\end{definition}

    \begin{proposition}[Existence of a class-$\classKappa$ bound for $\decay$]
        \label{prop:CBF_admiss}
        Let $\vhNonsmooth$ be admissible for $\invSet$ in the sense of
        Definition~\ref{def:superlevel_set_of_nonsmooth_h} and assume that
        $
        \liminf_{\substack{
    \vxVar\in\invSet,\;
    \operatorname{dist}(\vxVar,\partial\invSet)\to 0,\;
    \nabla\vhNonsmooth(\vxVar)\text{ exists}
}}
        \decay^\star(\vxVar)\ge 0.
        $
        Under dynamics \eqref{eq:dynamics}, there exists a function
        $\alpha \in \classKappa$ such that
        \begin{equation}
            \label{eq:nonsmooth_cbf_inequlatiy}
            \decay^\star(\vxVar)
            \ge
            -\alpha(\vhNonsmooth(\vxVar))
        \end{equation}
        for all $\vxVar \in \invSet$ for which
        $\decay^\star(\vxVar)$ exists.
    \end{proposition}

\begin{proof}
Since $\vhNonsmooth$ is locally Lipschitz and $\invSet$ is compact, it is Lipschitz continuous on $\invSet$. Hence, there exists $L > 0$ such that $\|\nabla \vhNonsmooth(\vxVar)\| \le L$ for all $\vxVar \in \invSet$ where $\nabla \vhNonsmooth(\vxVar)$ exists.
Moreover, since $\vf$ is continuous and $\invSet \times \admissU \times \admissD$ is compact, there exists $M > 0$ such that $\|f(\vxVar,\vuVar,\vdVar)\| \le M$  for all $(\vxVar,\vuVar,\vdVar) \in \invSet \times \admissU \times \admissD$. Therefore, $|\nabla \vhNonsmooth(\vxVar)^\top f(\vxVar,\vuVar,\vdVar)| \le L M$ for all $(\vxVar,\vuVar,\vdVar) \in \invSet \times \admissU \times \admissD$ where $\nabla \vhNonsmooth(\vxVar)$ exists, which implies that $\decay^\star(\vxVar)$ is bounded on $\invSet$.
For each $r \ge 0$, define
\begin{equation}
\decayHelper(r)
:=
\sup_{\substack{
\vxVar \in \invSet:\, \vhNonsmooth(\vxVar)=r, \\
\nabla \vhNonsmooth(\vxVar)\text{ exists}
}}
\max\{0,-\decay^\star(\vxVar)\},
\end{equation}
with the convention that $\decayHelper(r) := 0$ if the set over which the supremum is taken is empty.
Since $\invSet$ is compact and $\vhNonsmooth$ is continuous, the sets
$ \{ \vxVar \in \invSet \mid \vhNonsmooth(\vxVar) \ge r \} $ are compact for all $r \ge 0$.
Hence, the supremum defining $\decayHelper(r)$ is taken over a subset of a compact set, and since $\decay^\star$ is bounded, $\decayHelper(r)$ is finite.
By construction,
$\decay^\star(\vxVar)
\ge
-\decayHelper(\vhNonsmooth(\vxVar))$
for all $\vxVar \in \invSet$ where $\nabla \vhNonsmooth(\vxVar)$ exists.
By the boundary conditions \eqref{eq:def_nup} and \eqref{eq:def_semi_surf}, it holds that $\decay^\star(\vxVar) \ge 0$ for all $\vxVar$ with $\vhNonsmooth(\vxVar)=0$ where the gradient exists. Hence, $\decayHelper(0)=0$.
Define
$
\bar{\decayHelper}(r) := \sup_{s \in [0,r]} \decayHelper(s).
$
Then $\bar{\decayHelper}$ is finite, nondecreasing, satisfies $\bar{\decayHelper}(0)=0$, and $\decayHelper(r) \le \bar{\decayHelper}(r)$ for all $r \ge 0$.
By the assumption of Proposition~\ref{prop:CBF_admiss} and since
$\vhNonsmooth(\vxVar)>0$ in $\operatorname{Int}(\invSet)$,
it follows that $\bar{\mu}(r)\to0$ as $r\to0^+$.
Hence, $\bar{\mu}$ is continuous at $r=0$.
Since $\bar{\decayHelper}$ is finite, nondecreasing, and satisfies $\bar{\decayHelper}(0)=0$, a function $\alpha \in \classKappa$ can be constructed such that
$\bar{\decayHelper}(r) \le \alpha(r)$ for all $r \ge 0$.
Combining the above inequalities yields
\begin{equation}
    \decay^\star(\vxVar) \ge
-\decayHelper(\vhNonsmooth(\vxVar)) \ge
-\bar{\decayHelper}(\vhNonsmooth(\vxVar))
    \ge
    -\alpha(\vhNonsmooth(\vxVar))
\end{equation}
for all $\vxVar\in\invSet$ where $\nabla \vhNonsmooth(\vxVar)$ exists.
\end{proof}

\begin{remark}
   Proposition~\ref{prop:CBF_admiss} holds almost everywhere in $\invSet$,
which does not imply that the CBF condition holds almost everywhere along
every trajectory and is therefore insufficient to directly establish the
trajectory-wise Barrier Guarantee of \cite{hirsch.2025}.
\end{remark}

The construction method presented in \autoref{sec:construc_inv_set} yields a set $\invSet \subseteq \admissX$ satisfying the conditions of Definition~\ref{def:superlevel_set_of_nonsmooth_h}.
Consequently, by Proposition~\ref{prop:CBF_admiss}, any locally
Lipschitz function satisfying Definition~\ref{def:superlevel_set_of_nonsmooth_h}
and the regularity condition of Proposition~\ref{prop:CBF_admiss}
defines a feasible nonsmooth CBF for \eqref{eq:dynamics}.

    \begin{remark}
        A natural choice for $\vhNonsmooth$ is the signed distance function to the boundary $\partial \invSet$.
    This function directly encodes the geometry of $\invSet$ and is globally Lipschitz continuous.
\end{remark}

        However, not every  $\alpha \in \classKappa$ function leads to pointwise feasibility of the \gls{cbf} constraint even if $\invSet$ is robust control invariant by definition, as shown in \cite{ong.2025}. %
       To guarantee feasibility of a \gls{cbf} $\vhNonsmooth$ for all $\vxVar \in \invSet$, the function $\alpha$ must be chosen sufficiently steep. For a general choice of $\vhNonsmooth$, this may require a large gain of $\alpha$, resulting in aggressive and switching control inputs. While this does not compromise safety, it is undesirable in practice, as it counteracts the smooth behavior sought from \glspl{cbf}. Therefore, we introduce an optimization-based intervention that determines an admissible decay rate $\decay$ online.

\subsection{Runtime Intervention with Optimal-Decay CBF-QP}

    As motivated in \autoref{sec:introduction}, a nominal controller
$\controlNominal \in \admissFeedbackStrategies$
is typically employed to achieve a desired control objective.
However, near the boundary of $\invSet$, the nominal input must be adjusted to ensure safety.
    To this end, we adopt the optimal-decay \gls{cbf}-\gls{qp} formulation as in \cite{zeng.2021}.

    \begin{definition} [Optimal-Decay \gls{cbf}-\gls{qp}] \label{def:optimal_decay_QP}
   For all $\vxVar \in \invSet$, both a safe control input $\vuVar = \controlSafety(\vxVar) \in \admissU$ and an admissible decay factor $\omega^\star(\vxVar) \geq 0$ are obtained by solving
    \begin{subequations} \label{eq:optimal_decay_problem}
        \begin{align}
        &\underset{(\vuVar, \omega) \in \R{\sizeU+1}}{\operatorname{min}} \|\vuVar - \controlNominal(\vxVar) \|^2+p_\omega\left(\omega-\omega_{\text{ref}}\right)^2 \label{eq:optimal_decay_problem_obj}\\
        \text { s.t. } &  \min_{\vdVar \in \admissD} \nabla \vhNonsmooth(\vxVar) ^\top \vf(\vxVar, \vuVar, \vdVar) \geq-\omega \alpha_{\text{ref}}(\vhNonsmooth(\vxVar)), \label{eq:optimal_decay_cbf_ineq}\\
        & \vuVar \in \admissU,\label{eq:optimal_decay_set_u}\\
        & \omega \ge \omega_{\text{ref}}. \label{eq:optimal_decay_omega_ineq}
        \end{align}
    \end{subequations}
Here, $p_\omega > 0$ is a weighting factor, and $\omega_{\mathrm{ref}} \ge 0$, together with the reference function $\alpha_{\mathrm{ref}} \in \classKappa$, defines a desired nominal decay constraint on $\decay(\vxVar, \vuVar, \vdVar)$.
\end{definition}

The quantities $p_\omega$, $\omega_{\mathrm{ref}}$, and $\alpha_{\mathrm{ref}}$ are user-defined tuning parameters, while the actual constraint on the decay in \eqref{eq:optimal_decay_cbf_ineq} is scaled online via $\omega$. The penalty term in \eqref{eq:optimal_decay_problem_obj}, weighted by $p_\omega$, keeps $\omega$ close to $\omega_{\mathrm{ref}}$, while allowing it to increase when necessary to ensure feasibility of the constraint in \eqref{eq:optimal_decay_cbf_ineq}.
To avoid overly restrictive control, $\omega_{\mathrm{ref}}$ should be chosen sufficiently large. For $\omega = \omega_{\mathrm{ref}} = 0$, the condition reduces to $\decay(\vxVar, \vuVar, \vdVar) \ge 0$, preventing the system from approaching the boundary. In contrast, $\omega_{\mathrm{ref}} > 0$ enforces a nominal decay $\decay(\vxVar, \vuVar, \vdVar) \ge - \omega_{\mathrm{ref}} \alpha_{\mathrm{ref}}(\vhNonsmooth(\vxVar))$.

    \begin{proposition} \label{prop:pointwise_feasible}
        For every $\vxVar \in \invSet$ where $\nabla \vhNonsmooth(\vxVar)$ exists, the optimization problem in \eqref{eq:optimal_decay_problem} is pointwise feasible.
    \end{proposition}

\begin{proof}
Fix any $\vxVar \in \invSet$ where $\nabla \vhNonsmooth(\vxVar)$ exists.
By Definition \ref{def:gamma}, there exists a control input $\vuVar \in \admissU$ such that
$
\inf_{\vdVar \in \admissD} \decay(\vxVar, \vuVar, \vdVar)
=
\decay^\star(\vxVar).
$
By Proposition~\ref{prop:CBF_admiss}, there exists a function $\alpha \in \classKappa$ such that
$
\decay^\star(\vxVar)
\ge
-\alpha(\vhNonsmooth(\vxVar)).
$
For $\vhNonsmooth(\vxVar)>0$, choose
$
\omega
\ge
\max\left\{
\omega_{\mathrm{ref}},
\frac{\alpha(\vhNonsmooth(\vxVar))}
{\alpha_{\mathrm{ref}}(\vhNonsmooth(\vxVar))}
\right\}.
$
Then,
$
\inf_{\vdVar \in \admissD} \decay(\vxVar, \vuVar, \vdVar)
=
\decay^\star(\vxVar)
\ge
-\alpha(\vhNonsmooth(\vxVar))
\ge
-\omega \alpha_{\mathrm{ref}}(\vhNonsmooth(\vxVar)).
$
For $\vhNonsmooth(\vxVar)=0$, feasibility follows directly from
$\decay^\star(\vxVar)\ge0$ and $\alpha_{\mathrm{ref}}(0)=0$.
Hence, the optimization problem is pointwise feasible.
\end{proof}

\begin{remark}
Note that, in contrast to \cite{zeng.2021}, pointwise feasibility also implies invariance of $\invSet$. In particular, for all $\vxVar \in \partial \invSet$, there exists $\vuVar \in \admissU$ such that
$
\inf_{\vdVar \in \admissD} \decay(\vxVar, \vuVar, \vdVar) \ge 0,
$
which ensures robust control invariance of $\invSet$. This property is referred to as persistent feasibility in \cite{choi.2021}.
\end{remark}

\begin{remark}
At nondifferentiable points, \eqref{eq:optimal_decay_cbf_ineq} requires a suitable
generalized-derivative interpretation. Since $h_C$ is locally Lipschitz,
generalized derivatives provide a natural framework for extending the
pointwise CBF condition beyond differentiability points. Such a
generalized-derivative interpretation is consistent with
\cite{choi.2021} and \cite{hirsch.2025}. A formal treatment of the resulting
nonsmooth optimization problem is left for future work.
\end{remark}

\begin{proposition}{}
    For every $\vxVar \in \invSet$ where $\nabla \vhNonsmooth(\vxVar)$ exists, the optimization problem in \eqref{eq:optimal_decay_problem} admits a unique solution.
\end{proposition}

\begin{proof}
The proof follows the standard convexity argument for \gls{cbf}-\gls{qp}s (see, e.g., \cite{zeng.2021}). Due to the control-affine structure of \eqref{eq:dynamics_control_affine}, \eqref{eq:optimal_decay_cbf_ineq}
describes the convex halfspace
\begin{equation}
    \begin{aligned}
    \begin{bmatrix}
        \nabla \vhNonsmooth(\vxVar)^\top f_u(\vxVar) & \alpha_{\mathrm{ref}}(\vhNonsmooth(\vxVar))
    \end{bmatrix}
        & \begin{bmatrix}
        \vuVar  \\
        \omega
         \end{bmatrix} \\
          \geq  -  \min_{\vdVar \in \admissD} & \nabla \vhNonsmooth(\vxVar)^\top f_0(\vxVar,\vdVar).
    \end{aligned}
\end{equation}
Together with the convex halfspace defined by \eqref{eq:optimal_decay_omega_ineq} and the convex input set $\admissU$, this implies that the feasible set
of \eqref{eq:optimal_decay_problem} is convex, since the intersection of convex
sets preserves convexity {\cite[Sec.~2.3.1]{boyd.2004}}.
Moreover, it is nonempty due to the pointwise feasibility
established in Proposition~\ref{prop:pointwise_feasible}. Since the cost function \eqref{eq:optimal_decay_problem_obj} is strictly convex and the feasible set is nonempty and convex, the optimization problem is convex and therefore admits a unique solution \cite[Sec.~4.2.1]{boyd.2004}.
\end{proof}

\begin{remark}
The inner optimization over $\vdVar$ in \eqref{eq:optimal_decay_cbf_ineq} is independent of the specific combination of $(\vuVar,\omega)$ in \eqref{eq:optimal_decay_problem} and can therefore be solved offline.
However, for a general $\vhNonsmooth$, this disturbance does not coincide with the optimal disturbance of the underlying differential game in a costate sense (cf.~\eqref{eq:def_semi_surf}).
This mismatch does not compromise safety. At differentiable points of
$\partial\invSet$, the outward normal satisfies
$\vpVar=-c\nabla\vhNonsmooth(\vxVar)$ for some $c>0$.
Consequently, the \gls{ip} and semipermeability conditions
\eqref{eq:def_nup} and \eqref{eq:def_semi_surf} imply
$\rho^\star(\vxVar)\geq 0$.

\end{remark}

\subsection{CBF Construction via Nested Invariant Sets}

In the following, we present a systematic construction of a nonsmooth barrier function $\vhNonsmooth$ based on nested invariant sets within $\Scap$. To this end, we introduce a distance-based parametrization of $\Scap$ and define the family of superlevel sets
\begin{equation} \label{eq:superlevelset_family}
\Scap_\level = \{ \vxVar \in \R{\sizeX} \mid d_{\Scap}(\vxVar) \ge \level \},
\end{equation}
where $d_{\Scap} : \R{\sizeX} \to \R{}$ denotes the signed distance to the boundary $\partial \Scap$, i.e.,
\begin{equation}
d_{\Scap}(\vxVar) :=
\begin{cases}
\phantom{-}\inf_{\vyVar \in \partial \Scap} \|\vxVar - \vyVar\|, & \vxVar \in \Scap,\\
-\inf_{\vyVar \in \partial \Scap} \|\vxVar - \vyVar\|, & \vxVar \notin \Scap.
\end{cases}
\end{equation}

Let $\level_{\min}, \level_{\max} \in \R{1}$ with $\level_{\min} \le \level_{\max}$ define the considered range of superlevel sets.
For each $\level \in [\level_{\min}, \level_{\max}]$, we use the method described in \autoref{sec:construc_inv_set} to construct a robust control invariant set $\invSet_\level \subseteq \Scap_\level$
with captivity set $\Scap_\level$. If the construction fails, we set $\invSet_\level := \emptyset$.

For the nested-set construction, we consider the restriction of a
globally defined $\vhNonsmooth$ to the domain
$\invSet_{\beta_{\min}}$ and define this restriction
$
\vhNonsmooth:\invSet_{\level_{\min}}
\rightarrow [\level_{\min},\level_{\max}]
$
as
\begin{equation} \label{eq:cbf_superlevelset}
\vhNonsmooth(\vxVar)
:=
\sup \{ \level \in [\level_{\min}, \level_{\max}] \mid \vxVar \in \invSet_\level \}.
\end{equation}

On $\invSet_{\beta_{\min}}$, this representation of
$\vhNonsmooth$ admits a natural interpretation in terms of a game of
degree, which can be viewed as the quantitative counterpart to the
game-of-kind formulation (see \autoref{sec:game_of_kind}).

\begin{definition}[Game of Degree]
\label{def:game_of_degree}
Consider the dynamics \eqref{eq:dynamics}, the captivity set $\Scap$ defined in \eqref{eq:def_captivity_set}, and the players $\identPU$ and $\identPD$ employing strategies as in the game of kind. In contrast to the game of kind, the objective functional for measurable signals $\vu$ and $\vd$ is defined as the worst-case distance to $\partial \Scap$,
\begin{equation} \label{eq:obj_func_game_degree}
    \JGD(\vx_0, \vu, \vd) := \inf_{\tau \in [t_0,\infty)}
    d_{\Scap}\big(\vSolTrj(\tau; t_0, \vx_0, \vu, \vd)\big).
\end{equation}

\end{definition}

The associated value function is given by
\begin{equation} \label{eq:value_function_game_degree}
    \VGD(\vxVar) := \sup_{\vStrategyFeedback \in \admissFeedbackStrategies}
    \inf_{\vStrategyNA \in \admissNAStrategies}
    J_{\text{GD}}(\vxVar,
    \vStrategyFeedback(\vSolTrj(\cdot)),
    \vStrategyNA(\vSolTrj(\cdot), \vStrategyFeedback(\vSolTrj(\cdot)))).
\end{equation}

\begin{proposition} \label{prop:game_of_degree_solution}
Let the family of sets $\{\invSet_\level\}_{\level \in [\level_{\min}, \level_{\max}]}$
be constructed as described above for the family $\{\Scap_\level\}$ defined in \eqref{eq:superlevelset_family},
and let $\vhNonsmooth$ be defined as in \eqref{eq:cbf_superlevelset}.
Assume that for every $\level \in [\level_{\min}, \level_{\max}]$, the set $\invSet_\level \subseteq \Scap_\level$ coincides with the captivity zone of the
corresponding game of kind. Then the function $\vhNonsmooth$ coincides with the value function $V_{\text{GD}}$ of the game of degree, i.e.,
\begin{equation}
    \vhNonsmooth(\vxVar) = V_{\text{GD}}(\vxVar), \; \forall \vxVar \in \mathcal C_{\beta_{\min}}
\end{equation}
\end{proposition}

\begin{proof}
Consider $\vxVar\in \mathcal C_{\beta_{\min}}$ and distinguish two cases:

\textbf{Case 1:} $d_{\Scap}(\vxVar) = \vhNonsmooth(\vxVar)$: Then $\vxVar \in \partial \Scap_\level$ with $\level := \vhNonsmooth(\vxVar)$.
By definition of the captivity zone, there exists a feedback strategy $\vStrategyFeedback^\star$ such that for all disturbance strategies $\vStrategyNA \in  \admissNAStrategies$,
$
d_{\Scap}(\vSolTrj(t)) \ge \vhNonsmooth(\vxVar),  \forall t \in [t_0, \infty).
$
Moreover,
$
d_{\Scap}(\vSolTrj(t_0)) = d_{\Scap}(\vxVar) = \vhNonsmooth(\vxVar),
$
so that the infimum is attained at $t = t_0$, i.e.,
$
\inf_{t} d_{\Scap}(\vSolTrj(t)) = \vhNonsmooth(\vxVar).
$
Hence,
$
    \inf_{\vStrategyNA \in \admissNAStrategies} \JGD(\vxVar, \vStrategyFeedback^\star(\vSolTrj(\cdot)), \vStrategyNA(\vSolTrj(\cdot), \vStrategyFeedback^\star(\vSolTrj(\cdot)))) = \vhNonsmooth(\vxVar).
$

\textbf{Case 2:} $d_{\Scap}(\vxVar) > \vhNonsmooth(\vxVar)$:
Let $\level := \vhNonsmooth(\vxVar)$. By the definition of
$\vhNonsmooth$, no feedback strategy can guarantee
$d_{\Scap}(\vSolTrj(t)) \ge \level + \varepsilon$
for all $t \ge t_0$ and any $\varepsilon > 0$.
On the other hand, since $\vxVar \in \invSet_\level$ and
$\invSet_\level$ is the captivity zone of $\Scap_\level$,
there exists a feedback strategy $\vStrategyFeedback^\star$
such that
$d_{\Scap}(\vSolTrj(t)) \ge \level$
for all $t \ge t_0$ and all
$\vStrategyNA \in \admissNAStrategies$.
Hence,
$
\inf_{\vStrategyNA \in \admissNAStrategies}
\JGD(
\vxVar,
\vStrategyFeedback^\star(\vSolTrj(\cdot)),
\vStrategyNA(
\vSolTrj(\cdot),
\vStrategyFeedback^\star(\vSolTrj(\cdot))
))
=
\level
=
\vhNonsmooth(\vxVar).
$

For both cases, we have shown that there exists a feedback strategy $\vStrategyFeedback^\star$ such that
\begin{equation}
    \inf_{\vStrategyNA \in \admissNAStrategies} \JGD(\vxVar, \vStrategyFeedback^\star(\vSolTrj(\cdot)), \vStrategyNA(\vSolTrj(\cdot), \vStrategyFeedback^\star(\vSolTrj(\cdot)))) = \vhNonsmooth(\vxVar),
\end{equation}
which implies $ \VGD(\vxVar) \ge \vhNonsmooth(\vxVar)$.
On the other hand, by maximality of $\invSet_\level$, no control strategy can guarantee a strictly larger minimal distance. Hence,
$
\VGD(\vxVar) \le \vhNonsmooth(\vxVar)
$, and therefore,
$
\VGD(\vxVar) = \vhNonsmooth(\vxVar)
$.
\end{proof}

\begin{figure} [t]

\centering
\begin{tikzpicture}
    \node[anchor=south west, inner sep=0] (img) at (-0.3,0)
    {\includegraphics[width=0.8\columnwidth]{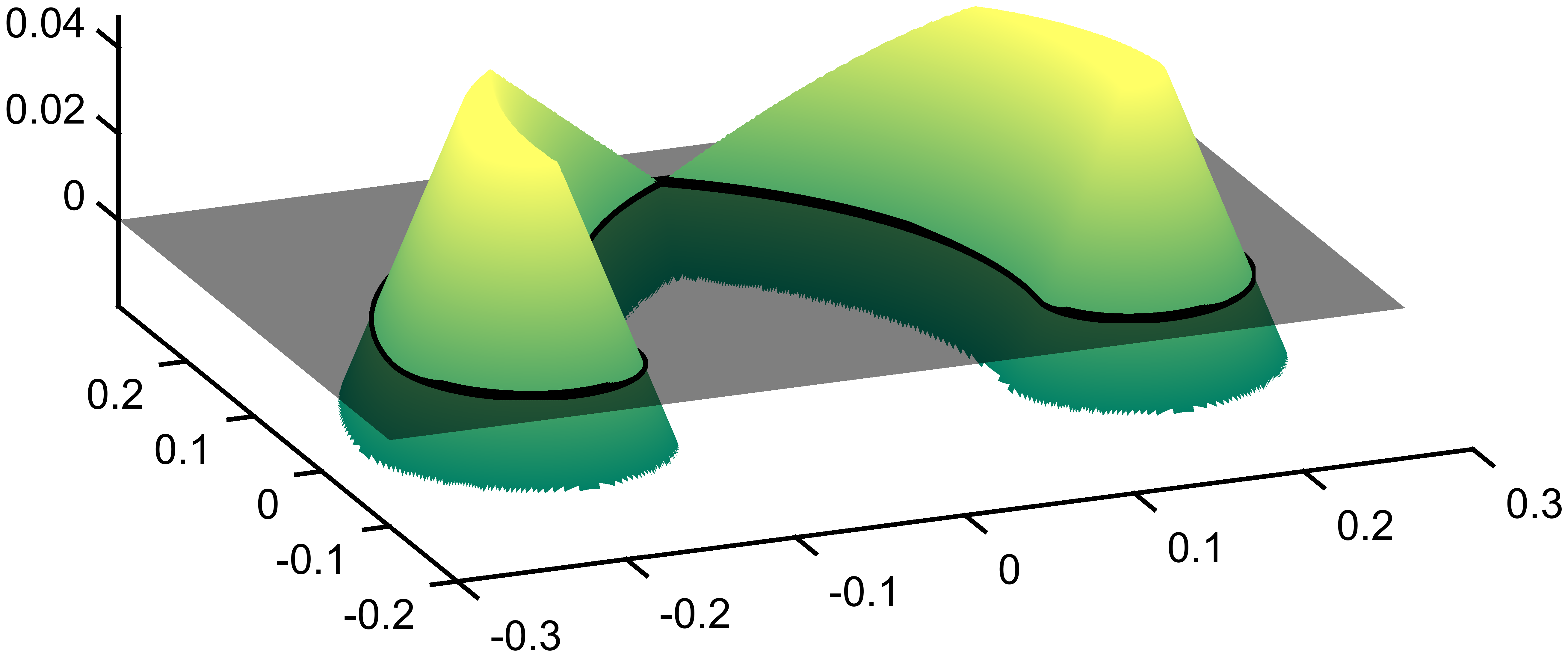}};
    \begin{scope}[
        x={(img.south east)},
        y={(img.north west)}
    ]

        \node[font=\footnotesize] at (0.67,0.043) {$\vxVar_1$};
        \node[font=\footnotesize] at (0.089,0.18) {$\vxVar_2$};
        \node[font=\footnotesize, rotate=90] at (-0.05,0.79) {$\vhNonsmooth(\vxVar)$};

    \end{scope}
\end{tikzpicture}
\caption{The \gls{cbf} $\vhNonsmooth(\vxVar)$ for System 2 (see \autoref{sec:results_cbf_construction}) is constructed via nested invariant sets $\{\invSet_\level\}$.}
\label{fig:CBF_3D}
\end{figure}

\begin{remark}
The case distinction in the proof directly yields that $\vhNonsmooth$ satisfies the \gls{hj}-type \gls{vi} associated with the game of degree \cite{choi.2021}. At points where $\vhNonsmooth$ is differentiable, the two cases from the proof imply:

\textbf{Case 1:}  $d_{\Scap}(\vxVar) = \vhNonsmooth(\vxVar)$: Then
$
d_{\Scap}(\vxVar) - \vhNonsmooth(\vxVar) = 0.
$

\textbf{Case 2:} $d_{\Scap}(\vxVar) > \vhNonsmooth(\vxVar)$:  Then $\vxVar$ lies on a semipermeable surface.
Using the semipermeability condition \eqref{eq:def_semi_surf} with outward normal $\vpVar = -\nabla \vhNonsmooth(\vxVar)$ yields
$
    \max_{\vuVar \in \admissU} \min_{\vdVar \in \admissD}
    \nabla \vhNonsmooth(\vxVar)^\top f(\vxVar,\vuVar,\vdVar) = 0.
$

Thus, almost everywhere, the following \gls{hj}-type \gls{vi} (cf. \cite{choi.2021}) holds
\begin{equation}
    0 = \min\left\{
        \max_{\vuVar\in\admissU}\min_{\vdVar\in\admissD}
        \nabla \vhNonsmooth(\vxVar)^\top f(\vxVar,\vuVar,\vdVar),
         d_{\Scap}(\vxVar)-\vhNonsmooth(\vxVar)
        \right\}.
\end{equation}

Hence, under the conditions of Proposition~\ref{prop:game_of_degree_solution}, $\vhNonsmooth$ coincides with the value function of the game of degree and satisfies the associated \gls{hj}-type \gls{vi} almost everywhere.
\end{remark}

\begin{remark}
The characterization of $\vhNonsmooth$ as the solution of the game of degree relies on  $\invSet_\beta$ coinciding with the
captivity zone of the corresponding game of kind. In practice, this condition may not always be satisfied, and the resulting $\vhNonsmooth$ should be interpreted as an approximation.
\end{remark}
Nevertheless, within the considered framework, the proposed construction yields a least restrictive \gls{cbf} based on the invariant set construction from Section~\ref{sec:construc_inv_set}. Hence, in combination with the optimal-decay \gls{cbf}-\gls{qp} (Definition~\ref{def:optimal_decay_QP}), Objective~2 is achieved.

\section{Numerical Examples} \label{sec:results}
We demonstrate the proposed construction of nonsmooth \glspl{cbf}, using both a signed-distance-based formulation and a value-function-based formulation via nested invariant sets, as well as the optimal-decay \gls{cbf}-\gls{qp}, on the following two systems:

1) \emph{Double Integrator System}:
We use the system considered in \cite{choi.2021} with state
$\vx(t) = [\vx_1(t),\vx_2(t)]^\top$, where $\vx_1(t)$ denotes the position and $\vx_2(t)$ the velocity.
Player \identPU\ determines the acceleration $\vu(t) \in [-0.5,0.5]$ while player \identPD\ acts as a disturbance on the velocity $\vx_2(t)$ with
$\vd(t) \in [-0.2,0.2]$ according to
\begin{equation}
\dot{\vx}(t)=
\begin{bmatrix}
\vx_2(t) + \vd(t) \\
0
\end{bmatrix}
+
\begin{bmatrix}
0 \\
1
\end{bmatrix}
\vu(t).
\end{equation}
Such a system describes the relative error dynamics between a double integrator and a
single integrator (see, e.g., motion planning for the vertical dynamics of a quadcopter in \cite{chen.2021}). The admissible set is  $\admissX = \{\vxVar \in \mathbb{R}^2 \mid \|\vxVar\|_2 \le 7\}$.

2) \emph{Homicidal Chauffeur Game}:
Consider the game formulated as in \cite{bohn.2025}. Player \identPU\ moves at constant velocity $v_\identPU = 1$ with a controllable turning rate $\vu(t) \in [-2\pi,2\pi]$ and aims to maintain proximity to  \identPD :
$\admissX = \{\vxVar \in \mathbb{R}^2 \mid \|\vxVar\|_2 \le 0.25\}$.
Player \identPD\ is more agile: it can change its heading $\vd(t) \in [-\pi,\pi]$ instantaneously due to an unbounded turning rate but moves with constant velocity $v_\identPD \approx 0.1 < v_\identPU$.
The relative dynamics between the two players is described in relative Cartesian coordinates $\vx(t) = [\vx_1(t),\vx_2(t)]^\top$ as
\begin{equation}
\dot{\vx}(t) =
\begin{bmatrix}
    v_\identPD \sin(\vd(t)) \\
    v_\identPD \cos(\vd(t)) - v_\identPU
\end{bmatrix}
+
\begin{bmatrix}
    - \vx_2(t) \\
     \vx_1(t)
\end{bmatrix}
\vu(t).
\end{equation}

\begin{figure} [t]

    \centering
    \definecolor{mycolor1}{rgb}{0.00000,0.44700,0.74100}%
\definecolor{mycolor2}{rgb}{0.85000,0.32500,0.09800}%
\definecolor{mycolor3}{rgb}{0.49400,0.18400,0.55600}%
\definecolor{mycolor4}{rgb}{0.46600,0.67400,0.18800}%
\definecolor{mycolor5}{rgb}{0.30100,0.74500,0.93300}%
\definecolor{mycolor6}{rgb}{0.63500,0.07800,0.18400}%
\definecolor{mycolor7}{rgb}{0.92900,0.69400,0.12500}%
\begin{tikzpicture}

\begin{axis}[%
width=0.6\columnwidth,
height=.17\columnwidth,
at={(0.758in,0.481in)},
scale only axis,
xmin=0.0,
xmax=0.28,
ymin=-0.02,
ymax=0.04,
xlabel={$\vxVar_1$},
ylabel={$\vhNonsmooth(\vxVar)$},
xticklabel style={font=\footnotesize},
yticklabel style={font=\footnotesize},
xlabel style={font=\footnotesize},
ylabel style={font=\footnotesize},
axis background/.style={fill=white},
axis x line*=bottom,
axis y line*=left,
grid=both,
legend style={
    at={(1.02,1)},
    anchor=north west,
    legend cell align=left,
    align=left,
    draw=white!15!black,
    font=\footnotesize,
    legend image code/.code={
    \draw[##1] (0,-0.113cm) -- (0.3cm,0.01cm);
}
}
]
\addplot [color={rgb,1:red,0.4; green,0.0; blue,0.5}, line width=1.0pt]
  table[row sep=crcr]{%
0.1	-0.0210465531525495\\
0.103469387755102	-0.0175988768614363\\
0.106938775510204	-0.0141628013945652\\
0.110408163265306	-0.0107235038662026\\
0.113877551020408	-0.00727317075607354\\
0.11734693877551	-0.0038175256969341\\
0.120816326530612	-0.000357355996245421\\
0.124285714285714	0.0030766950595768\\
0.127755102040816	0.00644628351452288\\
0.131224489795918	0.00980798913587887\\
0.13469387755102	0.0132051219947869\\
0.138163265306122	0.0165539690672437\\
0.141632653061224	0.0198443113282234\\
0.145102040816327	0.022955066397887\\
0.148571428571429	0.0257652526597255\\
0.152040816326531	0.0281423948114876\\
0.155510204081633	0.0300194476595629\\
0.158979591836735	0.0312724878770741\\
0.162448979591837	0.0320379662734938\\
0.165918367346939	0.0325571825523527\\
0.169387755102041	0.0328929230879549\\
0.172857142857143	0.0331131989482731\\
0.176326530612245	0.0332629968715231\\
0.179795918367347	0.0333861784553543\\
0.183265306122449	0.0334810182681438\\
0.186734693877551	0.0335566363519048\\
0.190204081632653	0.0336151065959878\\
0.193673469387755	0.0336604901057496\\
0.197142857142857	0.0336961968199294\\
0.200612244897959	0.0337232012695117\\
0.204081632653061	0.0337427509315359\\
0.207551020408163	0.0336972467534347\\
0.211020408163265	0.0333302886701355\\
0.214489795918367	0.0317046060285521\\
0.217959183673469	0.0288798648546763\\
0.221428571428571	0.0256048335509994\\
0.224897959183673	0.0222517545002253\\
0.228367346938776	0.0188853673075364\\
0.231836734693878	0.0155089385138311\\
0.23530612244898	0.0121240957946799\\
0.238775510204082	0.00873111227994816\\
0.242244897959184	0.00533225359359607\\
0.245714285714286	0.00192722469708711\\
0.249183673469388	-0.00148254214162574\\
0.25265306122449	-0.0048969356876711\\
0.256122448979592	-0.00831534634631997\\
0.259591836734694	-0.01173721916084\\
0.263061224489796	-0.0151617831579246\\
0.266530612244898	-0.0185887735201589\\
0.27	-0.0220201088397343\\
};
\addlegendentry{$\VGD(\vxVar)$}

\addplot [color={rgb,1:red,0.0; green,0.2; blue,0.6}, line width=1.0pt]
  table[row sep=crcr]{%
0.1	-0.0209470520705411\\
0.103469387755102	-0.0174843365586291\\
0.106938775510204	-0.0140214251431245\\
0.110408163265306	-0.0105583715786289\\
0.113877551020408	-0.00709513377212372\\
0.11734693877551	-0.00363176356404196\\
0.120816326530612	-0.000168228045379245\\
0.124285714285714	0.00329556801570804\\
0.127755102040816	0.00675928875405616\\
0.131224489795918	0.0102232495140192\\
0.13469387755102	0.013687435542629\\
0.138163265306122	0.0171515540905087\\
0.141632653061224	0.0206159310045446\\
0.145102040816327	0.0240803009301768\\
0.148571428571429	0.0275449246049084\\
0.152040816326531	0.0283\\
0.155510204081633	0.0283\\
0.158979591836735	0.0283\\
0.162448979591837	0.0283\\
0.165918367346939	0.0283\\
0.169387755102041	0.0283\\
0.172857142857143	0.0283\\
0.176326530612245	0.0283\\
0.179795918367347	0.0283\\
0.183265306122449	0.0283\\
0.186734693877551	0.0283\\
0.190204081632653	0.0283\\
0.193673469387755	0.0283\\
0.197142857142857	0.0283\\
0.200612244897959	0.0283\\
0.204081632653061	0.0283\\
0.207551020408163	0.0283\\
0.211020408163265	0.0283\\
0.214489795918367	0.0283\\
0.217959183673469	0.0283\\
0.221428571428571	0.0256493506869954\\
0.224897959183673	0.0222918461054461\\
0.228367346938776	0.0189230144946309\\
0.231836734693878	0.0155444687247326\\
0.23530612244898	0.0121576369376732\\
0.238775510204082	0.00876377839433991\\
0.242244897959184	0.00536354871983269\\
0.245714285714286	0.00195772337732707\\
0.249183673469388	-0.00145303688790681\\
0.25265306122449	-0.00486830664065948\\
0.256122448979592	-0.00828762098668179\\
0.259591836734694	-0.0117103855702584\\
0.263061224489796	-0.0151363332805488\\
0.266530612244898	-0.0185650626335212\\
0.27	-0.0219962532058953\\
};
\addlegendentry{$\vhNonsmooth(\vxVar)$}

\addplot [color=black, forget plot, line width=1.0pt]
  table[row sep=crcr]{%
0.0	0\\
0.3	0\\
};

\addplot [color=black, dashed, line width=1.0pt]
  table[row sep=crcr]{%
0.25	-0.025\\
0.25	0.05\\
};
\addlegendentry{$\partial \admissX$}

\fill[
    left color=black,
    right color=white,
    shading=axis,
    shading angle=90,
    opacity=0.1
]
(0.25,-0.025) rectangle (0.35,0.05);

\end{axis}
\end{tikzpicture}%
    \caption{
Slice  along the positive $\vxVar_1$-axis ($\vxVar_2 = 0$) of the value function $\VGD(\vxVar)$ and the constructed \gls{cbf} $\vhNonsmooth(\vxVar)$ based on nested invariant sets.
}
\label{fig:CBF_comparison}
\end{figure}
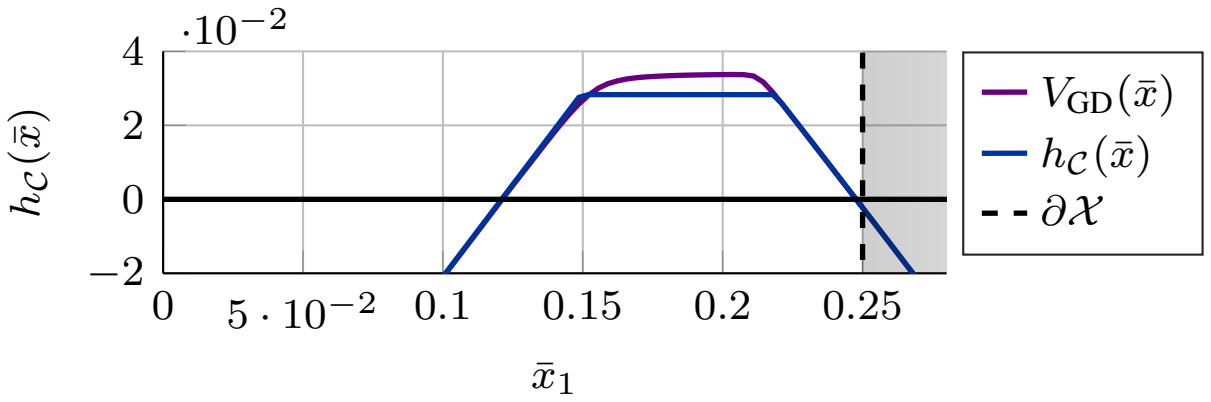

\subsection{CBF Construction via Captivity--Escape Game} \label{sec:results_cbf_construction}

For both systems, we set $\Scap = \admissX$ and construct the robust control invariant set $\invSet$ using the method presented in \autoref{sec:construc_inv_set}.
Based on $\invSet$, the nonsmooth \gls{cbf} $\vhNonsmooth(\vxVar)$ is constructed. For System 1, we employ a directional signed-distance function as a \gls{cbf}
\begin{equation} \label{eq:directional_SDF}
    \vhNonsmooth(\vxVar) :=
    \begin{cases}
        \phantom{-}\displaystyle \inf_{\substack{(y,\vxVar_2)\in \partial \invSet}} |\vxVar_1 - y|, & \vxVar \in \invSet, \\
        -\displaystyle \inf_{\substack{(y,\vxVar_2)\in \partial \invSet}} |\vxVar_1 - y|, & \vxVar \notin \invSet,
    \end{cases}
\end{equation}
to the boundary of the robust control invariant set $\invSet$.

For System 2, we employ the nested invariant set construction from Section~IV-C for $[\level_{\min}, \level_{\max}] = [-0.022, 0.032]$ with a resolution of $\Delta \level = \SI{5e-4}{}$. The computation time on an Intel Core i9-9900K is approximately $\SI{35}{\second}$. Fig.~\ref{fig:CBF_3D} shows the resulting \gls{cbf} $\vhNonsmooth(\vxVar)$. For comparison, the solution of the game of degree $\VGD(\vxVar)$ is computed using \gls{hj} reachability, parametrized as in \cite{bohn.2025}, requiring approximately 6 days on the same CPU at comparable resolution.
From Fig.~\ref{fig:CBF_comparison}, $\vhNonsmooth(\vxVar)$ closely matches $\VGD(\vxVar)$, consistent with Proposition~\ref{prop:game_of_degree_solution}, and in particular coincides near the boundary.\footnote{Applying the nested invariant set construction to System~1 yields analogous results, which are omitted for brevity.}

\begin{figure}[t]
    \centering
    \input{02_fig/tikz/int_cbf_traj.tex}
    \caption{Top: Robust control invariant set $\invSet$, with $\partial \invSet$ (black) in $\admissX$ (gray, dashed) for System 1. The color inside $\invSet$ indicates the safe control input $\controlSafety(\vxVar)$ obtained from the optimal-decay \gls{cbf}-\gls{qp} \eqref{eq:optimal_decay_problem}. Two trajectories starting at $\vx_0$ (black~$\times$) with $\vu(t) = \controlSafety(\vx(t))$ (blue) and with $\vu(t)$ from a standard \gls{cbf}-\gls{qp} (purple).
Bottom left: Corresponding control inputs $\vu(t)$ (respective colors) and the input constraints imposed by the optimal-decay \gls{cbf}-\gls{qp} (shaded blue).
Bottom right: Corresponding decay $\decay(\vx(t), \vu(t), \vd^\star(t))$ (respective colors), $- \alpha_{\mathrm{ref}} (\vhNonsmooth(\vx(t)))$ (black, dashed), and  $- \omega(t) \alpha_{\mathrm{ref}} (\vhNonsmooth(\vx(t)))$ from the optimal-decay \gls{cbf}-\gls{qp} (shaded blue).
}
\label{fig:optimal_decay}
\end{figure}

\subsection{Runtime Intervention via Optimal-Decay CBF-QP}
For both systems,  %
the safe control input $\vuVar = \controlSafety(\vxVar)$ is obtained via the optimal-decay \gls{cbf}-\gls{qp} \eqref{eq:optimal_decay_problem}.

For System 1, the nominal controller and reference decay are given by
$
\controlNominal(\vxVar) = -0.3\,(\vxVar_2 + 1.4)$ and $
\alpha_{\mathrm{ref}}(r) = 10^{-3} r
$. We compare a standard CBF-QP (see~\cite{ames.2017}), obtained by fixing $\omega = 1$ in \eqref{eq:optimal_decay_problem}, with the optimal-decay formulation using $p_\omega = 0.03$ and $\omega_{\mathrm{ref}} = 1$. As depicted in Fig.~\ref{fig:optimal_decay}, for a sample trajectory starting at $\vx_0$, the standard formulation becomes infeasible at approximately $t \approx 2\,\mathrm{s}$, since the required decay $- \alpha_{\mathrm{ref}} (\vhNonsmooth(\vx(t)))$ cannot be satisfied under the given input constraints. %
In contrast, the optimal-decay formulation remains feasible (see Proposition~\ref{prop:pointwise_feasible}) by adapting $\omega$ online. In particular, for the same initial condition $\vx_0$, feasibility is maintained at $t \approx 2\,\mathrm{s}$ by reducing the required decay $- \omega(t) \alpha_{\mathrm{ref}} (\vhNonsmooth(\vx(t)))$. Close to the boundary (from $t \approx 4\,\mathrm{s}$ onward), the decay increases and approaches the limit $\decay^\star(\vxVar) \ge 0$, thus ensuring invariance of $\invSet$.

\begin{figure}[t]
    \centering
    \input{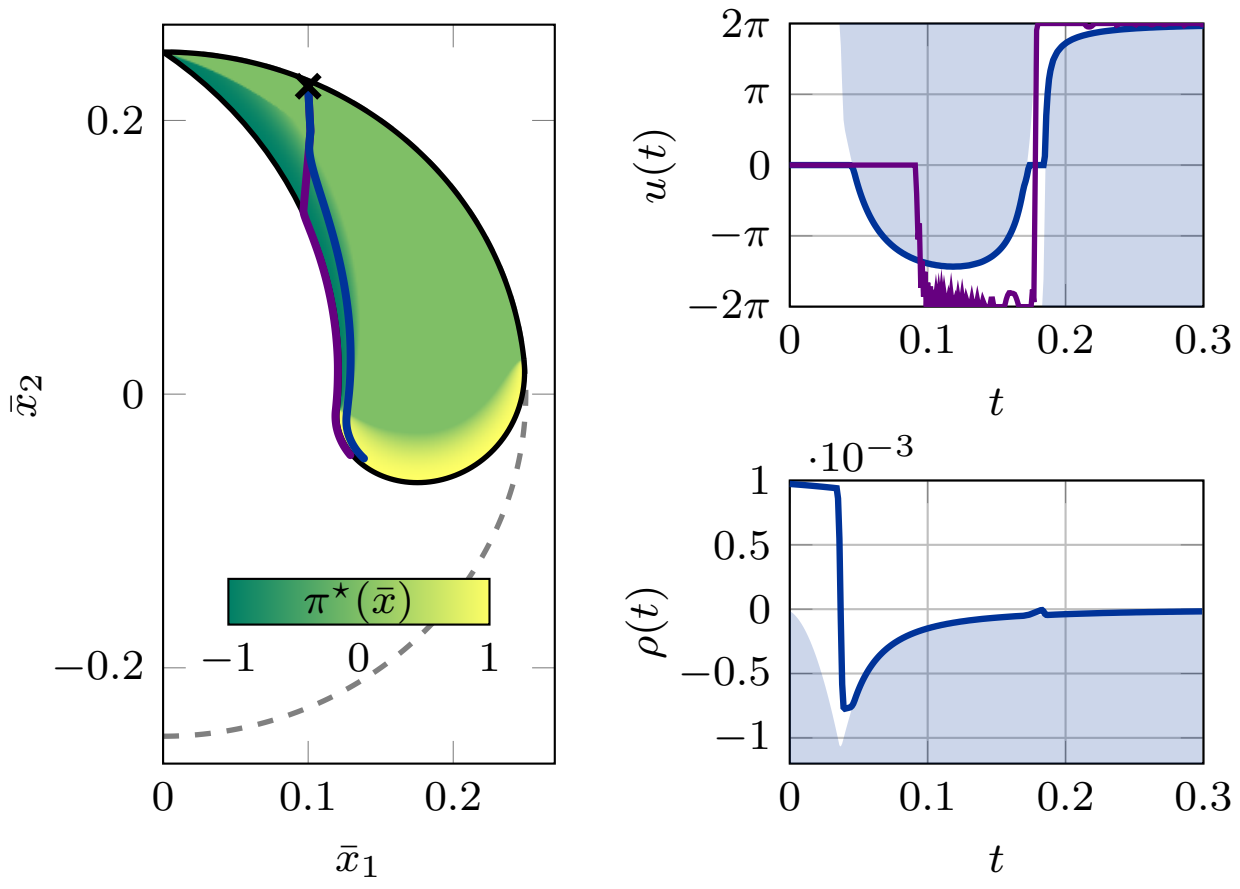}
    \caption{
Top: Positive symmetric half of $\invSet$ with $\partial \invSet$ (black) in $\admissX$ (gray, dashed) for System~2. The color inside $\invSet$ indicates the control input $\controlSafety(\vxVar)$ obtained from the optimal-decay \gls{cbf}-\gls{qp} \eqref{eq:optimal_decay_problem}. Two trajectories starting at $\vx_0$ (black~$\times$) with $\vu(t) = \controlSafety(\vx(t))$ (blue) and with $\vu(t)$ from a strategy that intervenes only at the boundary (purple).
Top right: Corresponding control inputs $\vu(t)$ (respective colors) and the input constraints imposed by the \gls{cbf}-\gls{qp} (shaded blue).
Bottom right: Decay $\decay(\vx(t), \vu(t), \vd^\star(t))$ (blue) within the \gls{cbf}-\gls{qp} and  $-  \alpha_{\mathrm{ref}} (\vhNonsmooth(\vx(t)))$ (shaded blue).
}
\label{fig:homicidal_chauffeur_CBF_QP_control}
\end{figure}

For System 2, we use
$ \controlNominal(\vxVar) = 0$ and $\alpha_{\mathrm{ref}}(r) = r^2$, and employ a standard CBF-QP by fixing $\omega = 1$. In contrast to System 1, an optimal-decay formulation is not required, as the \gls{cbf}-\gls{qp} is feasible for all $\vxVar \in \invSet$ as depicted in Fig.~\ref{fig:homicidal_chauffeur_CBF_QP_control}. This is because the constructed \gls{cbf} $\vhNonsmooth$ closely aligns with the value function $\VGD$ as depicted in Fig.~\ref{fig:CBF_comparison}, which ensures that a non-negative decay $\decay^\star(\vxVar) \ge 0$ can be achieved for all $\vxVar \in \{\vxVar \mid \vhNonsmooth(\vxVar) \in [\level_{\min}, \level_{\max}]\}$.
A comparison of a sample trajectory (see Fig.~\ref{fig:homicidal_chauffeur_CBF_QP_control}) of the \gls{cbf}-\gls{qp} with a trajectory based on a strategy that intervenes only at the boundary $\partial \invSet$ (see~\cite{bohn.2025,chen.2021}) shows a significant reduction in switching and chattering.

\subsection{Discussion}

The proposed construction method addresses Objective~1. It is computationally efficient, achieving significantly lower computation times than the state-of-the-art method in simulation. In addition, the close alignment of the \gls{cbf} with $\VGD$ indicates that the proposed method yields an efficient construction of \glspl{cbf} whose zero-superlevel set corresponds to the maximal robust control invariant set.

Furthermore, the simulation shows that the proposed method also addresses Objective~2. By deploying an optimal-decay \gls{cbf}-\gls{qp}, feasibility is ensured for all $\vxVar \in \invSet$. Moreover, the constraint on the decay increases  when approaching the boundary $\partial \invSet$, resulting in earlier intervention and smoother control compared to a switching control strategy.

\section{Conclusion}
\glsreset{cbf}
\glsreset{qp}
In this work, we have presented a systematic and computationally efficient approach that addresses the structural mismatch between invariant sets with nonsmooth boundaries and smooth \gls{cbf} formulations.
Building on an efficient method for computing invariant sets,
we show that barrier functions satisfying the proposed regularity
conditions and representing the resulting invariant sets through
their zero-superlevel sets constitute valid \glspl{cbf}.

We demonstrate the construction of such a \gls{cbf} using  a signed-distance function or, alternatively,  using nested invariant sets. In the latter case, the \gls{cbf} aligns with the value
function of the game of degree, through which the \gls{cbf} is determined in the state-of-the-art method.
In addition, we propose an optimal-decay \gls{cbf}-\gls{qp} with ensured feasibility that yields smooth control inputs without compromising safety.

Consequently, the proposed method efficiently exploits the full extent of robust control invariant sets and combines this with the favorable runtime properties of CBFs.

An important direction for future work is to strengthen the almost-everywhere CBF characterization toward one that ensures trajectory-wise barrier guarantees.

\printbibliography

\end{document}